# Tunable Ferroelectric Properties in Ruddlesden-Popper $BuA_2FA_{n-1}Pb_nBr_{3n+1}$ Halide Perovskite Thin Films for Next-Generation Piezoelectric Energy Harvesting Devices

Raja Sekhar Muddam[1], Qingping Wang[2], Tom Greig[3], Julia L. Payne[4], Steve Beeby[3], Matthew S. Dyer[5], Chris Bowen[2] and Lethy Krishnan Jagadamma[1]*

1. Energy Harvesting Research Group School of Physics and Astronomy SUPA University of St Andrews North Haugh, St Andrews, Fife KY16 9SS, UK
2. Department of Mechanical Engineering, University of Bath, Bath BA2 7AY, UK
3. Centre for Flexible Electronics and E-Textiles, School of Electronics and Computer Science, University of Southampton, Southampton SO17 1BJ, UK
4. School of Chemistry, University of St Andrews, North Haugh, St Andrews, Fife KY16 9ST, UK
5. Department of Chemistry, University of Liverpool, Liverpool L69 7ZD, UK

*E-mail: lkj2@st-andrews.ac.uk

## Abstract

Halide hybrid perovskite (HHP) thin films, with their tunable dimensionality and energy-harvesting properties, are key to emerging disruptive applications, such as the Internet of Things (IoT), to make the technology more sustainable by reducing its reliance on batteries. This work systematically investigates the piezoelectric energy harvesting potential of a two-dimensional Ruddlesden-Popper, $(BuA)_2FA_{n-1}Pb_nBr_{3n+1}$ [BuA = Butylammonium ($C_4H_9NH_3^+$), FA = Formamidinium ($CH(NH_2)_2^+$)] thin film HHPs with inorganic octahedra (n = 2-5) to unravel their structure-property-function relationship. Among the range of compositions investigated, the $n = 2$ Ruddlesden Popper phase $(BuA)_2FAPb_2Br_7$ thin films outperform other compositions in terms of the piezoelectric, ferroelectric and photo-induced piezoelectric energy harvesting properties, with high piezoelectric and pyroelectric coefficients of 70.7 pm $V^{-1}$ and 0.1 nC $cm^{-2}$ $K^{-1}$, respectively. Our experimental observation of high ferroelectric saturation polarisation ($P_s$) of 28 μC $cm^{-2}$ is supported by corresponding Density Functional Theory (DFT) calculations. Under IR illumination, the vibrational energy harvesting output voltage reached approximately 10-fold the value measured without illumination for the $(BuA)_2FAPb_2Br_7$ thin-film vibrational energy harvester and points to the possible existence of coupled electromechanical and photo-responsive phenomena. This study highlights

Ruddlesden-Popper $(BuA)_2FAPb_2Br_7$ thin films as multifunctional materials, where stable ferroelectricity, pyroelectricity and IR-light-enhanced piezoelectricity enable efficient energy harvesting, thereby offering new opportunities for integrated, lightweight, compact multisource energy harvesting devices.

# 1. Introduction

Multifunctional materials are evolving to integrate capabilities such as energy harvesting, sensing, and flexible electronics. These combined features are of primary importance for creating the next generation of self-powered wearable electronics and supporting the expansion of low-power microelectronics within the Internet of Things (IoT).[1] This growing demand has intensified the focus on multifunctional materials, including ferroelectric thin films, pyroelectrics and light-driven flexible piezoelectrics, which are essential components for energy conversion, stimuli detection and actuation due to their ability to respond under diverse operational conditions. Specifically, piezoelectric systems hold a vital role in self-powering the projected trillions of sensors associated with the IoT due to their inherent ability to convert ambient mechanical energy into electrical energy.[2]

Crucially, ferroelectric materials exhibit both piezoelectric and pyroelectric properties and are characterised by a spontaneous polarisation that can be reversed by applying an external electric field[3,4]. Ferroelectric materials exhibit a switchable polarisation due to their non-centrosymmetric polar crystal structure as a result of a lattice distortion that permits a stable dipole moment[5]. Representative materials including inorganic oxides such as lead zirconate titanate (PZT), barium titanate ($BaTiO_3$) as well as polymers such as β-phase polyvinylidene fluoride (PVDF) and its copolymers, constitute the backbones of existing ferroelectric and piezoelectric-based applications[6]. Despite their promising ferroelectric and piezoelectric properties[7], these inorganic materials are mechanically rigid, brittle and require complex fabrication methods due to the need for high-temperature processing (> 1000 °C). They also have difficulty in maintaining a precise stoichiometry when formed in a thin film architecture. In addition, these materials have inherent challenges when it comes to integration with flexible electronic applications due to a stiffness mismatch and adhesive force between the soft, mechanically flexible substrate and rigid inorganic materials[8]. While organic ferroelectric materials such as PVDF exhibit excellent mechanical flexibility, these materials have a high coercive field ($E_c$) of approximately 80 MV/m and a low remnant polarisation ($P_r$) in the range of 0.0035 $\mu C\ cm^{-2}$, along with a low melting point of less than 200 °C; these factors severely restrict their use in practical applications[9,10]. Thus, investigations to explore new ferroelectric and piezoelectric materials are active to fill the performance gap between inorganic and organic materials. These materials should ideally be lightweight, mechanically flexible, and suitable for integrating with smart portable electronic applications. In addition, these materials should have a high energy conversion efficiency (mechanical-to-electrical power conversion) and be processable at low temperatures to satisfy the demand for sustainable self-powering of IoT technologies and microelectronic devices.

Recently, hybrid halide perovskites (HHPs) have received significant research attention due to their impressive ferro- and piezoelectric properties in addition to their excellent photovoltaic performance[11,12]. Compared to the conventional 3D $ABX_3$ halide perovskites, their lower dimensional counterparts with the chemical formula $(A’)_2(A)_{n-1}B_nX_{3n+1}$ [where *A*’ is a bulky organic cation, *A* is a small organic cation, *B* is a metal cation, and *X* is a halide anion], have shown promising ferroelectric properties, in particular the 2D Ruddlesden-Popper (R-P) phase[5,13]. However, reports of ferroelectricity in HHP thin films are less common than those on bulk HHPs. This is primarily due to the challenges associated with producing high-quality 2D R-P phase thin films that exhibit reproducible ferroelectricity, as verified through a variety of complementary characterisation techniques. Among the few reports available on ferroelectric HHP thin films, most are in the form of a solar cell architecture[14–16]. In 2022, Zhang *et al.* were the first group to report the saturated reversible ferroelectric properties in $CsGeI_3$ thin films, which were processed at 400 °C[17]. The challenges associated with single-crystal HHP ferroelectrics are that they are mechanically brittle and are unsuitable for integration with compact, flexible piezoelectric energy harvesters. In our previous work, we demonstrated the potential of 2D halide perovskite thin films for harvesting energy from multiple sources and showed barrier layers improved the reproducibility of ferroelectric properties in these films [18].

In this work, we investigate the ferroelectric and piezoelectric properties of thin film R-P HHPs of $(BuA)_2FA_{n-1}Pb_nBr_{3n+1}$ (where $n$ ranges from 2 to 5) [BuA = Butylammonium ($C_4H_9NH_3^+$), FA = Formamidinium ($CH(NH_2)_2^+$)]. The focus of the work is on assessing the potential of these thin films as next-generation multifunctional materials for self-powered flexible electronics. The selection of the Ruddlesden-Popper halide perovskites $(BuA)_2FA_{n-1}Pb_nBr_{3n+1}$ (n = 2–5) is primarily motivated by the structural flexibility introduced by the linear butylammonium ($BuA^+$) spacer cation. The rotational freedom of this soft organic spacer can induce non-centrosymmetric distortions, including enhanced octahedral tilting, thereby increasing the polarization of the crystal lattice. Unlike rigid aromatic spacer cations, the introduction of a structurally flexible aliphatic $BuA^+$ cation is expected to enable polarization switching at lower electric fields due to reduced steric constraints. Moreover, the formamidinium ($FA^+$) cation is more polarizable than smaller cations, such as methylammonium ($MA^+$), while its larger size and stronger hydrogen-bonding interactions with the halide framework further promote octahedral distortion. Their layered crystal structure also allows the organic spacer and inorganic framework to be systematically engineered to tune their structural, dielectric, ferroelectric, and piezoelectric properties.[16, 18]

Our study reveals that the layered $(BuA)_2FAPb_2Br_7$ ($n = 2$) HHPs thin film exhibits a high saturation polarisation ($P_s$) of 28 $\mu C\ cm^{-2}$, and this value is higher than the $P_s$ values reported for 2D R-P single crystals such as $(4,4\ \text{difluoropiperidinium})_4AgBiI_8$ (10.5 $\mu C\ cm^{-2}$, 50 Hz), $(BuA)_2CsPb_2Br_7$ (BuA = butylammonium) (4.2 $\mu C\ cm^{-2}$, 50 Hz) and $(BuA)_2EA_2Pb_3Br_{10}$ (EA = ethylammonium) (5 $\mu C\ cm^{-2}$, 40 Hz)[19–21]. The high experimentally measured $P_s$ value was further verified using the density functional theory (DFT) simulations. Such a strong saturation polarisation is exceptional in the soft HHPs crystal structures and confirms their intrinsic ferroelectric properties and potential for integration with flexible electronics. Beyond its ferroelectric behaviour, all the $n = 2$ to 5 compositions of $(BuA)_2FA_{n-1}Pb_nBr_{3n+1}$ thin films are shown to exhibit a very strong infrared (IR) light response for mechanical energy harvesting. Under IR illumination, the vibrational energy harvesting output voltage reached approximately 10-fold the value measured without illumination. Notably, the pyroelectric coefficient of $(BuA)_2FAPb_2Br_7$ is estimated to be approximately 0.1 $nC\ cm^{-2}\ K^{-1}$, which is one of the highest values reported to date in the 2D HHPs. In addition, mechanically flexible piezoelectric nanogenerators of $(BuA)_2FA_{n-1}Pb_nBr_{3n+1}$ based thin film HHPs demonstrated robust performance under dynamic mechanical forces and human biological motions. Collectively, these results establish Ruddlesden-Popper $n = 2$ phase of $(BuA)_2FAPb_2Br_7$ thin films as a versatile platform for multi-source energy harvesting in flexible ferroelectric electronics, thereby bridging optoelectronic and electromechanical functionalities in next-generation IoT devices.

# 2. Results and Discussion

## 2.1 Microstructural and Optical Properties

**Figure 1**a shows the X-ray diffraction (XRD) patterns of $(BuA)_2FA_{n-1}Pb_nBr_{3n+1}$ ($n$ = 2 and 3) thin films produced using a blade coating method under ambient conditions, and photographs of these films are shown in Figure S1a. The nominal $n$ value is used to represent the composition of the films, which is based on the starting precursor stoichiometry. Figure S2 shows the XRD patterns of the compositions ranging from $(BuA)_2FA_{n-1}Pb_nBr_{3n+1}$ ($n$ = 1 to 5) [$(BuA)_2PbBr_4$, $(BuA)_2FAPb_2Br_7$, $(BuA)_2FA_2Pb_3Br_{10}$, $(BuA)_2FA_3Pb_4Br_{13}$ and $(BuA)_2FA_4Pb_5Br_{16}$], which are represented as $n$ = 1, 2, 3, 4 and 5. To evaluate the phase purity of all samples and to take into account the preferred orientation of thin film samples, XRD measurements were conducted on both the thin films (as deposited on the glass/Al substrate) and in powder form (in the form of material that was scraped off from the thin film). The powder form data provides better averaging statistics, meaning that it is easier to identify any secondary phases that may be present in the sample. A detailed comparison between the experimental and simulated XRD patterns (Figure 1a and S2) reveals a mismatch between the starting precursor stoichiometry and the final film composition, as the nominal $n = 2$ precursor stoichiometry yields a mixed-phase film containing both $n = 1$ and $n = 2$ phases, whereas the nominal $n = 3$ precursor stoichiometry consistently results in a single-phase $n = 2$ composition. Furthermore, the higher nominal stoichiometries ($n = 4$ and $n = 5$) show no unique low-angle diffraction peaks corresponding to those R-P phases; instead, they yield mixed 2D/3D XRD patterns with peaks showing the dominant 3D $FAPbBr_3$ phase (Figure S2) along with the $n = 2$ phase. Based on these findings from XRD analysis, to ensure phase consistency, subsequent investigations in this manuscript focus primarily on the *nominal* starting stoichiometry of $n = 3$ that corresponds to the R-P $n = 2$ phase of $(BuA)_2FAPb_2Br_7$. Hence, hereafter, the *nominal* phase of $n = 3$ means the R-P $n = 2$ phase of $(BuA)_2FAPb_2Br_7$ thin films. A brief discussion of the properties of the other nominal $n$ values (mixed 2D and 2D/3D phases) is also included for completeness.

Figure 1b shows the crystal structure of the $n = 2$ R-P phase of $(BuA)_2FAPb_2Br_7$ thin film, which consists of double-layered $[Pb_2Br_7]$ units with alternate arrangement of butylammonium cations along the *a*-axis. In addition, the FA organic A cation is embedded in the cages formed by $PbBr_6$ octahedra. The XRD peak positions match that of the simulated XRD pattern of the polar orthorhombic $Cmc2_1$ phase, as reported previously in single crystal $(BuA)_2FAPb_2Br_7$[22]. The polar nature of this composition originates from the small angle distortion of the $PbBr_6$ octahedra and the permanent dipole moment from the organic spacer cation (BuA) and the FA cation. The orientation of the ordered organic cations and their dynamic freedom of molecular motion play a crucial role in the generation of a polarisation along the *c*-axis. Moreover, the large size of the organic cation, such as FA, compared to MA, can modify the equatorial Pb-Br-Pb angle and the Pb-Br bond length. The crystal structure obtained through DFT, shown in Figure 1b, shows that the Pb−Br−Pb bond angle (152.9°) deviates from the ideal value of 180° by 27°. Here, the distortion of the $PbBr_6$ octahedra can be quantified by calculating the bond length distortion, $\Delta d$ and the bond angle variance, $\sigma^2$.[23,24] The bond length distortion was calculated using $\Delta d = \frac{1}{6}\sum\left[\frac{(d_n-d)}{d}\right]^2$, where $d_n$ is the individual Pb-Br bond length and $d$ is the average Pb-Br bond length. The bond angle variance was calculated using $\sigma^2 = \sum_{i=1}^{11}\left(\frac{\theta_i-90}{11}\right)^2$, where $\theta_i$ are the Br-Pb-Br bond angles and when all $\theta_i$ are 90°, the octahedron is undistorted. This leads to bond length distortion, $\Delta d$, of $2.42 \times 10^{-4}$ and bond angle variance, $\sigma^2$ of 21.56 implying the lattice distortion. The hydrogen bond between the $Br^-$ and the $BuA^+$ distorts the $PbBr_6$ octahedral cage, which increases the lattice asymmetry. This enhanced distortion promotes ferroelectric behaviour and contributes to the spontaneous polarization observed in $(BuA)_2FAPb_2Br_7$ halide perovskites. [25–28]. Detailed descriptions of the XRD patterns of all the other nominal phases are given in the SI.

Figure 1c shows the UV-Vis absorption spectra of the R-P $n = 2$ phase of $(BuA)_2FAPb_2Br_7$ thin films. A sharp absorption edge ~456 nm is seen for these films and agrees with the previously reported absorption properties of $(BuA)_2FAPb_2Br_7$ single crystal by Li et al.[29] Figure S3 shows the UV-Vis absorption spectra of the $(BuA)_2FA_{n-1}Pb_nBr_{3n+1}$ for the nominal starting precursor compositions of ($n$ = 2, 4 and 5) thin films. Figure 1d shows the differential scanning calorimetry (DSC) plot of $(BuA)_2FAPb_2Br_7$ thin films. The endothermic and exothermic phase transition peaks are approximately 321.1 K and 317.2 K, respectively and these phase transition temperatures agree with the previous $n = 2$ HHPs report[30]. Our previous study on $(BuA)_2PbBr_4$ ($n = 1$) thin films revealed a sharp endothermic phase transition temperature at ~ 386 K.[18] However, after adding the FA organic molecule to these $(BuA)_2FA_{n-1}Pb_nBr_{3n+1}$ perovskites, the phase transition temperature decreases to ≈ 321 K. This change may be due to the composition $n = 1$ having a single inorganic $PbBr_6$ octahedra layer that is separated by bulky butylammonium ($BuA^+$) spacers, which leads to strong interlayer interaction. In contrast, for HHPs where compositions of $n \geq 1$ possess flexible FA and BA organic cations connections that are separated by more inorganic $PbBr_6$ octahedra, leading to a lower binding energy, which results in requiring lower thermal energy to change their phase. To supplement the phase transition from DSC data, temperature-dependent dielectric function measurements were carried out as shown in Figure 1e. Here, the phase transition temperature is well aligned with the DSC observation, which is approximately 320 K to 328 K. The dielectric constant (relative permittivity) of the $(BuA)_2FAPb_2Br_7$ thin films is approximately 150 at 0.1 Hz, which is higher than many 2D HHPs reports[5]. This increased dielectric constant may be attributed to the greater contributions of space charge and interfacial polarisation at 0.1 Hz frequency[31]. The DSC and temperature-dependent dielectric function plots of the $(BuA)_2FA_{n-1}Pb_nBr_{3n+1}$ thin film series for the nominal starting precursors ($n$ = 2, 4 and 5) HHPs and the corresponding description are shown in Figure S4 (a and b). The endothermic and exothermic peak enthalpies of $(BuA)_2FAPb_2Br_7$ thin films are approximately 3.3 and 2.6 J $g^{-1}$. The thermal hysteresis between the endothermic and exothermic peaks is ≈ 4–5 K, which arises due to the structural relaxation of the molecules during heating and cooling cycles. The change in entropy ($\Delta S$), calculated using the relation of $\Delta S = \frac{\Delta H}{T}$, here $\Delta H$ is the enthalpy and $T$ is the temperature[32], is 16.7 J $mol^{-1}$ $K^{-1}$. Consequently, the configurational degeneracy ($N$) is derived using the $\Delta S = RlnN$, where $R$ is the gas constant (8.314 J $mol^{-1}$ $K^{-1}$)[33], and the $N$ value for the composition $n$ = 2 HHP is approximately 7.4. This implies that $(BuA)_2FAPb_2Br_7$ has approximately 7 to 8 accessible microscopic configurations (or states) that contribute to the observed change in entropy. Among the ranges of nominal $n$ values considered in this study, the $(BuA)_2FAPb_2Br_7$ films show the lowest $N$ value, implying a high degree of order and stronger spontaneous polarisation properties.

The surface morphology of the $(BuA)_2FAPb_2Br_7$ thin film is shown in Figure 1f. The presence of layered sheet-like features is clearly observable in the field emission scanning electron microscopy (FESEM) image. The average domain sizes of these layered features range from ~ 2–5 µm. The SEM images of $(BuA)_2FA_{n-1}Pb_nBr_{3n+1}$ (nominal phases $n$ = 2, 4 and 5) thin films are shown in Figure S5a and again show layered morphological features. The layered surface features of these films were further confirmed with an optical microscope, and the corresponding images are shown in Figure S5b.

Figures 1g and Figure S6 (a and b) show the Raman spectra of $(BuA)_2FA_{n-1}Pb_nBr_{3n+1}$ ($n$ = 2 to 5) HHPs thin films. The spectrum is divided into two parts, which range from 10 to 350 $cm^{-1}$ and 350 to 2000 $cm^{-1}$. The Raman peaks below 350 $cm^{-1}$ primarily correspond to the vibrational modes of the inorganic (Pb-Br) sublattice cage[34]. The peaks at 55, 80, and 131 $cm^{-1}$ correspond to Pb-Br bending and stretching; these peak positions align well with the previous reports in $(MHy)_2PbBr_4$ (methylhydrazinium)[35], below 350 $cm^{-1}$. The Raman shift corresponding to the polar phase is at 55 $cm^{-1}$, since it represents the lattice instability that creates a permanent dipole between $Pb^{2+}$ and $Br^{-}$. This peak is visible for all the $(BuA)_2FA_{n-1}Pb_nBr_{3n+1}$ (nominal $n$ = 2 to 5). However, by increasing the nominal $n$ value from 2 to 5, the peak positions at 55, 80, and 131 $cm^{-1}$ remain the same but become broader, and this could be due to the formation of a mixed phase[36].

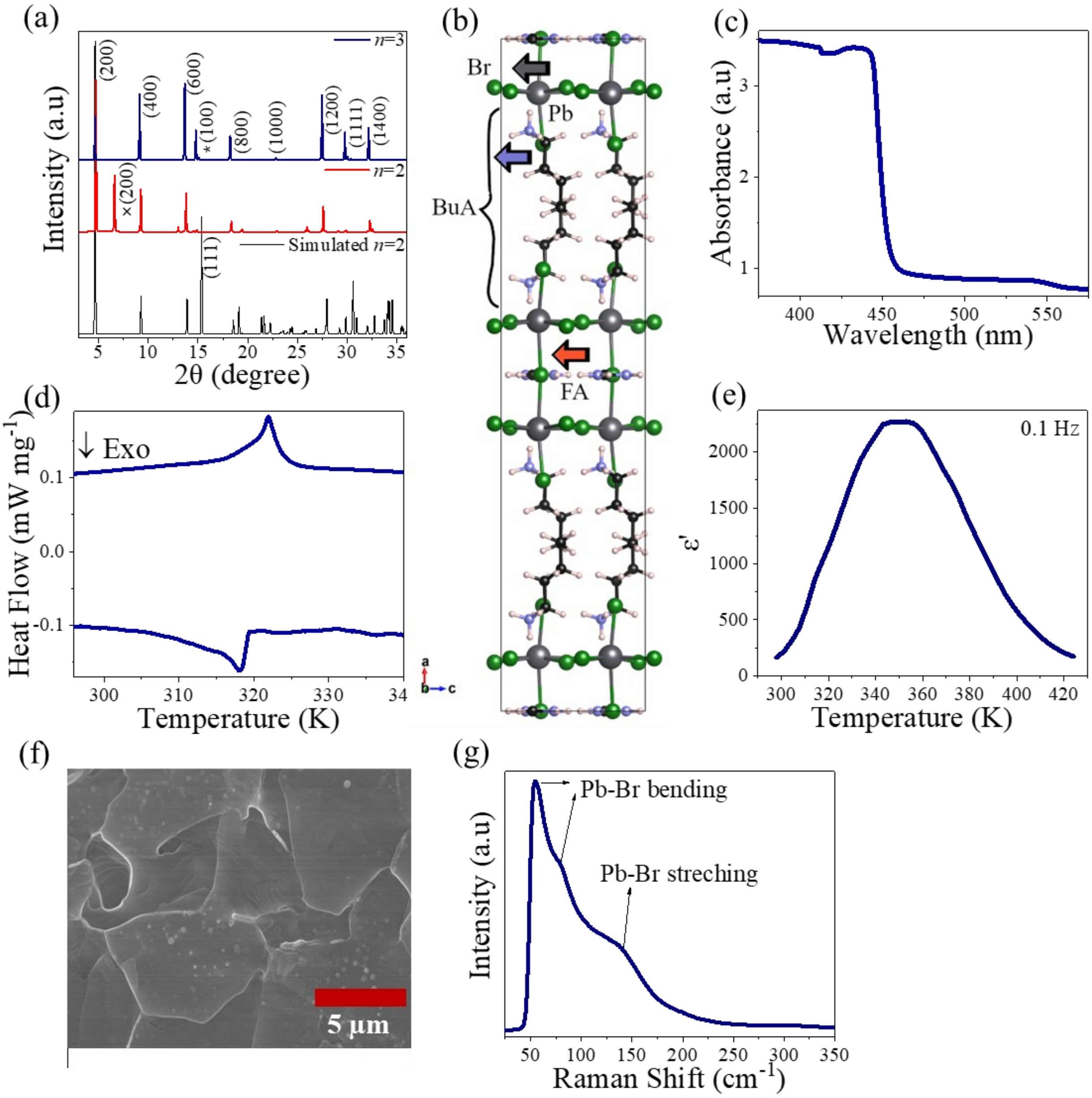

**Figure 1**: (a) X-ray diffraction (XRD) pattern of $(BuA)_2FAPb_2Br_7$ ($n$ = 2) and $(BuA)_2FA_2Pb_3Br_{10}$ ($n$ = 3) ($n$ = 2 and 3 are nominal phases), (b) $(BuA)_2FAPb_2Br_7$ HHP crystal structure in polar phase, (c) UV-Visible absorbance spectrum of R-P $n$ = 2 phase of $(BuA)_2FAPb_2Br_7$ thin films, (d) Differential scanning calorimetry (DSC) of $(BuA)_2FAPb_2Br_7$ thin films, (e) Dielectric constant variation with temperature of Ruddlesden-Popper $n$ = 2 phase

of $(BuA)_2FAPb_2Br_7$ thin films, (f) Field emission spectroscopy (FESEM) images of $(BuA)_2FAPb_2Br_7$ thin film, (g) Raman spectrum of $(BuA)_2FAPb_2Br_7$ thin films for the wavenumber range of 0 to 350 $cm^{-1}$.

## 2.2 Ferroelectric Characterisation

**Figure 2**a is the stacked device structure of glass/Al/$(BuA)_2FA_{n-1}Pb_nBr_{3n+1}$ (nominal $n = 2$ to 5)/PCBM (barrier layer)/Al used in this study for ferroelectric characterisation. Figure 2b and 2c shows the ferroelectric polarisation-electric field (*P-E*) and current-electric field (*I-E*) plots (as a double y–axis) of the R-P $n = 2$ phase of $(BuA)_2FAPb_2Br_7$ thin films without and with, a PCBM barrier layer. Here, the $n = 2$ phase exhibits a saturated hysteresis *P-E* loop with sharp current peaks as a result of ferroelectric domain switching at the coercive field, and confirms these compositions have excellent ferroelectric properties. The saturation polarisation ($P_s^+$) value is 28 $\mu C\ cm^{-2}$ at 0.1 Hz, and the respective current switching occurs near the coercive field around 135 $kV\ cm^{-1}$. These polarisation values are close to those of thin film inorganic ferroelectric materials such as PZT and $BaTiO_3$ where reported $P_s$ values from the *P-E* loop measurements are 21 $\mu C\ cm^{-2}$ and 16 $\mu C\ cm^{-2}$ at 1 kHz, respectively.[37,38] In addition, the obtained $P_s$ values in our study are higher than previously reported in single crystal $(BuA)_2FAPb_2Br_7$ ($n = 2$) HHPs, which is approximately 4 $\mu C\ cm^{-2}$ at 40 Hz[39]. The ferroelectric hysteresis loops are broken and unsymmetric at higher frequencies (1 Hz), as shown in Figures S7 (a and b), with corresponding $P_s$ values of 5.8 and 6 $\mu C\ cm^{-2}$ for nominal phases of $n = 2$ and $n = 3$, respectively. At higher frequencies, the ferroelectric dipole switching time is shorter, which results in quenching the effective dipole moment, and leads to a decrease in the overall polarisation. Work by Chengmin Ji also observed a similar response in a single crystal 2D-$(C_4H_9NH_3)_2PbCl_4$ HHPs[40] where the ferroelectric saturation polarization is 2.5 and 1.7 $\mu C\ cm^{-2}$ at 10 and 66.6 Hz, respectively.[40] The room temperature dielectric constant of our $n = 2$ $(BuA)_2FAPb_2Br_7$ thin films is approximately 150 at 0.1 Hz, and this value is much higher than the dielectric function of organic PVDF polymers of 20 at 0.1 Hz[41], thereby indicating the superior polarization response. The *P-E* hysteresis loops of the $n = 2$ $(BuA)_2FAPb_2Br_7$ thin films processed at 343 K, which is above the phase transition temperature (~320 K), showed no evidence of ferroelectric response (Figure S7c). At this elevated temperature, the ferroelectric material undergoes a transition from a ferroelectric to a non-ferroelectric phase, which is further in agreement with DSC and temperature-dependent dielectric analysis [Figures 1d & e]. The *P-E* loops and associated current switching of Al/$(BuA)_2FA_{n-1}Pb_nBr_{3n+1}$ (nominal $n = 2$, 4 and 5)/Al) and the related description are shown in Figure S7 (d to f).

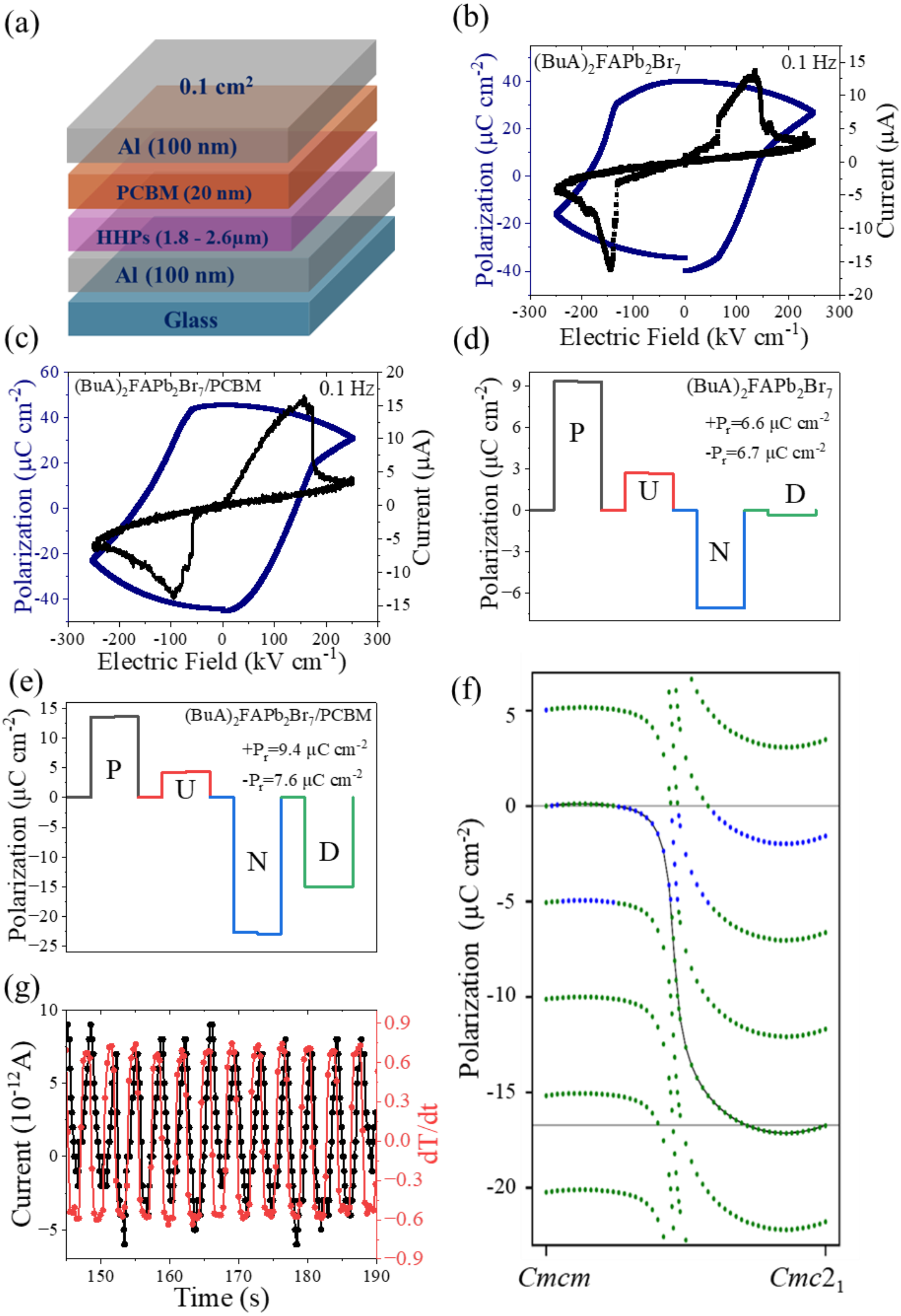

**Figure 2:** (a) Ferroelectric device architecture of Al/$(BuA)_2FA_{n-1}Pb_nBr_{3n+1}$ ($n$ = 2 to 5)/PCBM (barrier layer)/Al thin film, (b) Polarization – electric field (*P-E*) loop with current switching

of $n$=2 R-P phase $(BuA)_2FAPb_2Br_7$ thin films without PCBM barrier layer, (c) *P-E* loop with current switching for $(BuA)_2FAPb_2Br_7$ thin films with PCBM barrier layer, (d) PUND measurement of $n = 2$ $(BuA)_2FAPb_2Br_7$ thin films without PCBM barrier layer, (e) PUND measurement of $n = 2$ $(BuA)_2FAPb_2Br_7$ thin films with PCBM barrier layer, (f) Density functional modern theory of polarization of $(BuA)_2FAPb_2Br_7$ crystal structure, (g) pyroelectric current response of Al/ $(BuA)_2FAPb_2Br_7$/Al structure.

In thin-film ferroelectrics, barrier/passivation layers are often beneficial in suppressing the interfacial defects.[18,42] As a result, PCBM is a widely used passivating and interfacial layer for halide perovskite photovoltaic devices.[43] After adding a PCBM layer over the R-P $n = 2$ phase of $(BuA)_2FAPb_2Br_7$ thin films, the ($P_s^+$) polarisation value increases to 32 $\mu C\ cm^{-2}$ at 0.1 Hz, as shown in Figure 2c. However, after adding the PCBM in nominal $n = 4$ and $n = 5$ compositions, the ferroelectric features continue to be lossy, as shown in Figure S7 (h and i). This lossy behaviour could be due to the relatively higher contribution of 3D $FAPbBr_3$ in these phases, as revealed from the XRD investigation (Figure S2). Our results show that the addition of PCBM enhances the polarisation value and improves the device yield.

The level of polarisation from the ferroelectric *P-E* hysteresis loop is a combination of both a switchable (ferroelectric) and non-switchable (resistive and capacitive effect) polarisation. The PUND (Positive-Up-Negative-Down) measurement has been carried out to measure the true ferroelectric polarisation. The PUND measurement plots of the R-P $n = 2$ phase of $(BuA)_2FAPb_2Br_7$ thin films, with and without a PCBM barrier layer, are shown in Figures 2d and 2e. The corresponding PUND measurement plots of nominal $n$ = 2, 4 and 5 phases are shown in Figures S8a to S8f. The extracted remnant positive and negative switchable polarisation values of $(BuA)_2FAPb_2Br_7$ thin films from the PUND measurement are +6.6 and −6.7 $\mu C\ cm^{-2}$ (without PCBM) and +9.4, −7.6 $\mu C\ cm^{-2}$ (with PCBM). The uneven remnant polarisation values (both $P_s^+$ and $P_s^-$) from the PUND measurement confirm the presence of asymmetric ferroelectric *P-E* loops. The enhanced polarisation values observed with a PCBM layer in the PUND measurement strongly indicate a reduction in leakage current. The leakage current behaviour of nominal $n$ = 2 to 5 HHPs thin films is shown in Figure S8g. After adding the PCBM, the leakage current is substantially reduced and for energy harvesting and FERAM applications, the leakage current should be minimised to prevent output power loss and data corruption, respectively. The reduction of leakage current observed in the $n$ = 2 to 5 thin films after the incorporation of PCBM is in alignment with the increased ferroelectric polarisation observed from the corresponding devices. The P–E hysteresis measurements reveal consistently higher polarization values for the R-P n = 2 phase of $(BuA)_2FAPb_2Br_7$ composition compared to the other nominal compositions (n =1, 2, 4, 5), with a further enhancement upon the incorporation of a PCBM passivation layer, as corroborated by the statistical distribution presented in the box plot in Figure S7j. However, the switchable polarisation (6.0 $\mu C\ cm^{-2}$ at 0.1 Hz) estimated through PUND measurements is comparable to the polarisation value (4.0 $\mu C\ cm^{-2}$ at 40 Hz) previously reported for the $(BuA)_2FAPb_2Br_7$ single crystals. The apparent $P_s$ value of 28 $\mu C\ cm^{-2}$ obtained at 0.1 Hz from conventional P-E loop measurements may contain significant low-frequency non-ferroelectric contributions, including ionic migration, leakage currents, and interfacial polarization effects.

To validate and confirm the experimental ferroelectric polarisation values of the $(BuA)_2FAPb_2Br_7$ crystal structure, density functional theory (DFT) calculations following the modern theory of polarisation were carried out. Figure 2f shows branches of the DFT calculated levels of polarisation using the Berry phase approach while gradually displacing the structure of $(BuA)_2FAPb_2Br_7$ from a non-polar reference structure in *Cmcm* to the DFT optimised structure in $Cmc2_1$. The blue dots represent the calculated values modulo of the quantum of polarisation ($-5\ \mu C\ cm^{-2}$), and the green dots represent the values where integer multiples of this quantum of polarisation have been added. Following the continuous branch from the known value of zero polarisation for the *Cmcm* structure leads to a calculated value of $-16.7\ \mu C\ cm^{-2}$ for the DFT optimised structure in relatively good agreement with the experimentally determined value 9.4 $\mu C\ cm^{-2}$ from the PUND measurements. The pyroelectric response of the $(BuA)_2FAPb_2Br_7$ thin film was investigated to estimate the change in polarisation during a temperature variation. The pyroelectric short circuit current *(I)* is directly proportional to, and in phase with, the rate of temperature change ($dT/dt$), as shown in Figure 2f. Since all ferroelectric materials are pyroelectric, this response exhibits a clear, stable, and reproducible pyroelectric effect under modulated heating. The pyroelectric coefficient ($p$) of $(BuA)_2FAPb_2Br_7$ was calculated to be 0.1 $nC\ cm^{-2}\ K^{-1}$, using the equation $p = \frac{I_{sc}}{A\frac{dT}{dt}}$, where $A$ is the effective electrode area of the device (0.1 $cm^2$) and $I_{sc}$ is the short circuit current. This $p$ value is comparable to previously reported layered halide perovskites, such as $(NPA)_2(EA)_2Pb_3Br_{10}$ (1, NPA = neopentylamine, EA = ethylamine), and $(BuA)_2MAPb_2Br_7$, which have pyroelectric coefficients of 0.81 $nC\ cm^{-2}\ K^{-1}$, and $1.5 \times 10^{-4}\ nC\ cm^{-2}\ K^{-1}$, respectively[18,44].

## 2.3 Piezoelectric Properties

The direct longitudinal piezoelectric coefficient ($d_{33}$) of Al/$(BuA)_2FA_{n-1}Pb_nBr_{3n+1}$ (nominal phases of $n = 2$ to 5)/Al/glass devices were measured using the Berlincourt method. For the R-P $n = 2$ phase of $(BuA)_2FAPb_2Br_7$ thin films the $d_{33}$ coefficient is found to be 4.9 pC $N^{-1}$. The average $d_{33}$ measured for the nominal phase of $n = 2$ to 5 is shown in Figure S9a, along with the corresponding description. The obtained $d_{33}$ value (ranging from 3.5 to 5.5 pC $N^{-1}$) is comparable or slightly greater, than similar 2D halide perovskites previously reported, such as $(BuA)_2MAPb_2Br_7$ (2–2.5 $pCN^{-1}$)[18], $(BuA)_2PbBr_4$ (3.5–4 $pCN^{-1}$)[18], [R-1-(4-chlorophenyl)ethylammonium]$_2PbI_4$ and [S-1-(4-chlorophenyl)ethylammonium]$_2PbI_4$ (3 pC $N^{-1}$)[45]. Figure 3a shows the piezoelectric force microscopy (PFM) phase and amplitude plots of $(BuA)_2FAPb_2Br_7$ thin film. The closed butterfly amplitude loop and $180^o$ phase shift confirm the piezoelectric and ferroelectric responses, respectively. The indirect piezoelectric coefficient ($d_{33}^{eff}$) of $(BuA)_2FAPb_2Br_7$ thin films estimated from the PFM amplitude plot is 70.7 pm $V^{-1}$. Similarly, the PFM amplitude and phase plots of nominal $n = 2$, 4 and 5 phases are shown in Figure S9 (c to h) along with a description. The $n = 2$ phase $(BuA)_2FAPb_2Br_7$ exhibits the highest direct and indirect piezoelectric coefficients. The $d_{33}^{eff}$ of 70.7 pm $V^{-1}$ is the highest reported value among the 2D halide perovskites. The $d_{33}^{eff}$ value previously reported includes MDABCO-$NH_4I_3$ (12.8 pm $V^{-1}$)[46], $(BuA)_2CsPb_2Br_7$ (63.3 pm $V^{-1}$)[47], $MAPbI_3$ (6 pm $V^{-1}$), $MASnI_3$ (20.8 pm $V^{-1}$)[48], and $CsPbBr_3$ (7.7 pm $V^{-1}$)[48]. A detailed overview of the higher $d_{33}^{eff}$ values from PFM as compared to the $d_{33}$ Berlincourt method is given in the SI. The reported piezoelectric coefficients ($d_{33}^{eff}$, $d_{33}$) of related halide perovskite materials are summarized in Table S1 and compared with that of the n = 2 RP of $(BuA)_2FAPb_2Br_7$. To further assess the reliability of our PFM measurements a bias-dependent amplitude response, together with the associated phase hysteresis data is provided [(S9 (h) & (i)].

Previous research has shown that the introduction of FA ions in 2D perovskites can result in enhanced stacking orientation (oriented growth), and larger domains, both of which favour larger dipole moments[49]. The larger domain features (~5 μm) of $(BuA)_2FAPb_2Br_7$ thin film are evident from the SEM image shown in Figure 1f. In addition, the FA cation has a larger ionic radius than the common A-site cations such as $MA^+$ and $Cs^+$, which in turn increases the lattice strain and distortion in the octahedral units. These factors can account for enhanced symmetry breaking and a stronger piezoelectric response. This enhanced piezoelectric response of R-P $n = 2$ phase $(BuA)_2FAPb_2Br_7$ is consistent with its superior ferroelectric polarization and switching behaviour as discussed in section 2.2. Notably, the nominal $n = 2$ to 5 HHP thin films phase transition voltage (ΔV), calculated from the PFM phase plot, is approximately 2.5, 1.6, 0.8, and 0.9 V, respectively, and this voltage decreases with increasing the nominal $n$ value. This voltage represents the electric field required to switch the dipole orientation, which is determined by the intrinsic strength of the dipoles and resistance to switching. This difference may be attributed to thinner inorganic slabs ($PbBr_6$) and more organic molecules in lower $n = 2$ HHPs contributing more charge screening, leading to a higher coercive field.

## 2.4 Piezoelectric Energy Harvesting

The flexible piezoelectric energy harvesting device architecture used in the present study is PET/ITO/$(BuA)_2FA_{n-1}Pb_nBr_{3n+1}$ (nominal $n = 2$ to 5)/PCBM/PDMS/ITO/PET (PDMS= polydimethylsiloxane, ITO = indium tin oxide, PET = polyethylene terephthalate), as shown in Figure 3b. The peak to peak (open circuit voltage, $V_{oc}$) piezoelectric voltage and current (short circuit current, $I_{sc}$) of piezoelectric devices based on $(BuA)_2FAPb_2Br_7$ thin films due to a periodically applied force of 20 N are 20 V, and 2.10 µA, respectively, are shown in Figure 3c. The corresponding $V_{oc}$, and $I_{sc}$ plots of nominal phases of $n = 2$, 4 and 5 are shown in Figure S10 (a and b). For the piezoelectric device comprising of the active layer of $n = 2$ phase $(BuA)_2FAPb_2Br_7$, the output voltage and current exhibit a linear relationship with the applied force (Figure S10c and d); this would be expected for the direct piezoelectric effect. The peak-to-peak piezoelectric voltage and currents are 4.0, 8.5, 12.5, 20 V and 0.3, 0.6, 1.4, 2.1 µA for forces of 1, 5, 10 and 20 N, respectively, as shown in Figure S10 (c and d). Overall, the $n = 2$ phase $(BuA)_2FAPb_2Br_7$ exhibits higher piezoelectric voltage and current compared to the nominal $n = 2$, 4, and 5 compositions, and this could be attributed to their higher piezoelectric coefficients (indirect and direct). The measured piezoelectric voltage and current outputs for this composition are higher than the earlier reports: ($MAPbI_3$, 2.7 V, 140 nA $cm^{-2}$)[50], ($CSSnPbI_3$, 4V, 200 nA)[51], ($MAPbCl_3$, 1.5 V, 50 nA)[52] and (MDABCO-$NH_4I_3$, 15.9 V, 54.5 nA)[53]. These promising piezoelectric properties can be attributed to the specific choice of organic cations (such as FA, MA and BuA), and the halide component (Br, I and Cl), both factors significantly impact the piezoelectric properties[54].

After adding a PCBM barrier on the top of $(BuA)_2FAPb_2Br_7$ thin films, both the peak-to-peak piezoelectric voltage and current are enhanced and are 24 V and 3.3 µA respectively, as shown in Figure 3c. Without a PCBM, the values are reduced to 20 V and 2.1 µA. For the nominal composition of $n = 2$, 4 and 5 a similar enhancement with PCBM incorporation is also observed, where the results are shown in Figure S10 (a and b). Since the piezoelectric effect is a surface-charge-dependent mechanism, surface passivation due to the addition of a PCBM layer plays a crucial role in improving the piezoelectric signal.[55–58]. Previously, Kim *et al*. observed that the use of a P3HT-PCBM polymer layer on top of piezoelectrically-active zinc oxide (ZnO) thin films reduces oxygen vacancy defects, thereby enhancing the output voltage from 0.1 V to 1.5 V, and the current from 3 µA to 5 µA[59]. A range of passivating layers were successfully implemented on piezoelectric materials previously, such as PCBM on PVDF[60], carbon nanotubes on ZnO nano disks[61], and sulfur on $MoS_2$[62]. Figure 3d shows the piezoelectric voltage response of $(BuA)_2FAPb_2Br_7$ thin films at different poling voltages, and the corresponding piezoelectric output voltage increases linearly with the applied poling electric field. The peak-to-peak piezoelectric voltages rise to 26 V, 27 V, and 30 V for poling electric field of 25, 100 and 200 kV $cm^{-1}$ poling, respectively. The piezoelectric voltage increases after poling, indicating an improved alignment of charge dipoles within the HHPs material. This leads to an even more homogeneous and pronounced piezoelectric effect. These findings are consistent with previous reports on poling in piezoelectric HHPs[63]. Similarly, the box plots shown in Figure S10e illustrate the variations in piezoelectric voltage and current across $BA_2FA_{n-1}Pb_nBr_{3n+1}$ (n = 2 – 5) devices, both with and without the PCBM barrier layer. Among the investigated compositions, the piezoelectric device based on the n = 2 Ruddlesden–Popper (R-P) phase of $(BuA)_2FAPb_2Br_7$ exhibits a higher average piezoelectric voltage and current than the other compositions (nominal n = 2, 4 & 5). These results demonstrate the comparatively stronger piezoelectric response of the R-P n = 2 HHP devices, consistent with the trends observed in the preceding results. Furthermore, the variations in voltage ($\Delta V$) and current ($\Delta I$) are relatively comparable across the different compositions, ranging from approximately 3–4 V and 0.3–0.5 µA, respectively.

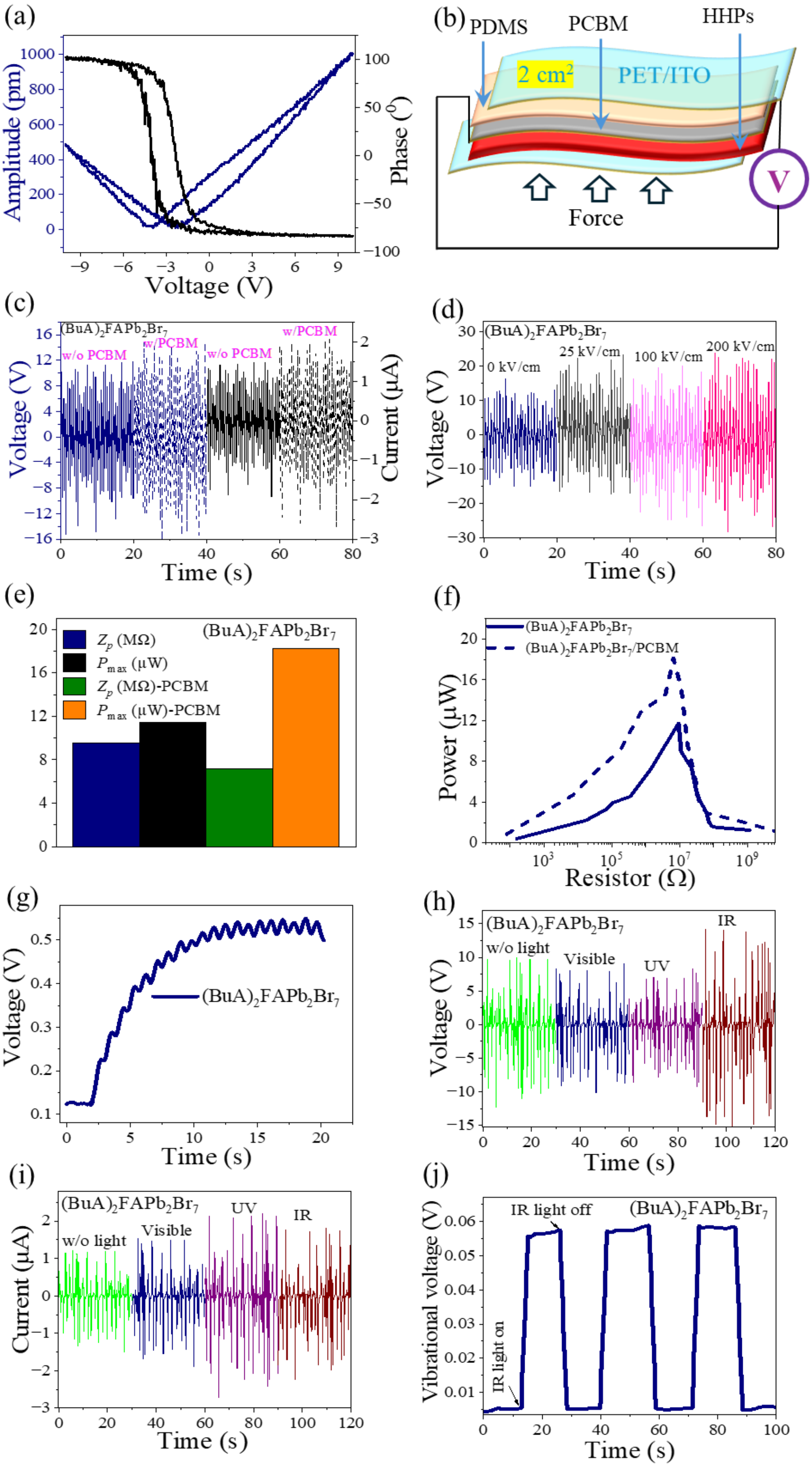

(a)
Amplitude (pm)
1000
800
600
400
200
0
Phase ($^0$)
100
50
0
−50
−100
−9 −6 −3 0 3 6 9
Voltage (V)
(b)
PDMS
PCBM
HHPs
2 $cm^2$
PET/ITO
V
Force
(c)
$(BuA)_2FAPb_2Br_7$
w/o PCBM
w/PCBM
w/o PCBM
w/PCBM
Voltage (V)
16
12
8
4
0
−4
−8
−12
−16
Current (µA)
2
1
0
−1
−2
−3
0 20 40 60 80
Time (s)
(d)
$(BuA)_2FAPb_2Br_7$
0 kV/cm
25 kV/cm
100 kV/cm
200 kV/cm
Voltage (V)
30
20
10
0
−10
−20
−30
0 20 40 60 80
Time (s)
(e)
$(BuA)_2FAPb_2Br_7$
$Z_p$ (MΩ)
$P_{max}$ (µW)
$Z_p$ (MΩ)-PCBM
$P_{max}$ (µW)-PCBM
20
16
12
8
4
0
(f)
$(BuA)_2FAPb_2Br_7$
$(BuA)_2FAPb_2Br_7$/PCBM
Power (µW)
20
16
12
8
4
0
$10^3$ $10^5$ $10^7$ $10^9$
Resistor (Ω)
(g)
$(BuA)_2FAPb_2Br_7$
Voltage (V)
0.5
0.4
0.3
0.2
0.1
0 5 10 15 20
Time (s)
(h)
$(BuA)_2FAPb_2Br_7$
w/o light
Visible
UV
IR
Voltage (V)
15
10
5
0
−5
−10
−15
0 20 40 60 80 100 120
Time (s)
(i)
$(BuA)_2FAPb_2Br_7$
w/o light
Visible
UV
IR
Current (µA)
2
1
0
−1
−2
−3
0 20 40 60 80 100 120
Time (s)
(j)
$(BuA)_2FAPb_2Br_7$
IR light off
IR light on
Vibrational voltage (V)
0.06
0.05
0.04
0.03
0.02
0.01
0 20 40 60 80 100
Time (s)

**Figure 3**: (a) Piezoelectric force microscopy (PFM) hysteresis amplitude and phase plot of Al/$(BuA)_2FAPb_2Br_7$ thin films, (b) Piezoelectric energy harvesting device architecture (PET/ITO/ $(BuA)_2FA_{n-1}Pb_nBr_{3n+1}$ ($n$= 2 to 5)/PCBM (barrier layer)//PDMS/ITO/PET), (c) Open circuit voltage ($V_{oc}$) and short-circuit current ($I_{sc}$) of R-P $n = 2$ phase of $(BuA)_2FAPb_2Br_7$ thin-film piezoelectric device, with and without PCBM, (d) Effect of poling on the open-circuit voltage of $(BuA)_2FAPb_2Br_7$ piezoelectric device, (e) Bar graph showing characteristic impedance ($Z_p$) and maximum power ($P_{max}$) of $(BuA)_2FAPb_2Br_7$ piezoelectric device, (f) Piezoelectric power of $(BuA)_2FAPb_2Br_7$ devices at various load resistances, (g) Capacitor charging behavior of $(BuA)_2FAPb_2Br_7$ piezoelectric devices, (h) and (i) Piezoelectric voltage and current effects of $(BuA)_2FAPb_2Br_7$ piezoelectric devices subject to different light sources, (j) Vibrational voltage output of $(BuA)_2FAPb_2Br_7$ piezoelectric device under IR light illumination.

The characteristic impedance ($Z_p$), of a $(BuA)_2FA_{n-1}Pb_nBr_{3n+1}$ (nominal $n$ = 2 to 5) piezoelectric device with and without a PCBM layer is calculated using the formula derived from Ohm's law in equation 1:

$$Z_p = \frac{V_{oc}}{I_{sc}} = \frac{\text{Open cicuit voltage}}{\text{Short cicuit current}} \approx \frac{1}{wC_p} \quad (1)$$

The characteristic impedance is a critical parameter for determining the efficiency of the piezoelectric devices, and a high internal capacitance (lower characteristic impedance) is desirable. A high internal capacitance minimises the leakage currents in the piezoelectric device, and power losses within the device are primarily due to dielectric and mechanical damping rather than resistive heating.[64] In addition, by knowing $Z_p$, one can optimise the load resistance which is a key principle for maximising power transfer during energy harvesting. After adding the PCBM layer on top of $(BuA)_2FAPb_2Br_7$ HHPs, $Z_p$ decreases from 9.5 MΩ to 6.9 MΩ, as shown in Figure 3e. A similar decrease in $Z_p$ is observed in all nominal compositions of $n$ = 2, 4 and 5 as shown in Figure S10f implying that PCBM incorporation has increased the internal capacitance of the corresponding piezoelectric devices. Even though both a voltage and current enhancement are achieved after adding the PCBM layer, the current enhancement is more pronounced than the voltage [see Figure 3c]. This could be attributed to the role of PCBM in substantially reducing the interfacial contact resistance between the perovskite active layer and the top metal electrode, in addition to its passivation effect[65].

For maximum power transfer, the external load $Z_L$ should be matched to the characteristic impedance $Z_p^*$ as per the maximum power transfer theorem. Under the resistive matching condition, for maximum power transfer, shown in equation 2 below.

$$P_{\text{max}} \; = \; = \frac{v^2}{4R_p} \quad (2)$$

Where $R_p$ is the source resistance of the piezoelectric device and is expected to be lowered due to PCBM alleviating the interfacial contact resistance.

The decreased characteristic impedance $Z_p$ after adding the PCBM in the R-P $n = 2$ phase of $(BuA)_2FAPb_2Br_7$ thin films, significantly affected the maximum power transfer from 11.4 µW to 18.1 µW, as shown in Figure 3f. The maximum power transfer in $(BuA)_2FAPb_2Br_7$ piezoelectric devices, both without and with PCBM, was observed over a wide range of external load resistances ($R_L$) from 1 Ω to 100 GΩ, as shown in Figure 3f. The optimal power transfer was found at load resistances of 9.2 MΩ and 6.5 MΩ, corresponding to power levels of 10.7 µW and 18.4 µW without and with PCBM, respectively. For all nominal $n = 2$, 4 and 5 phases, the characteristic impedance $Z_p$ (with and without PCBM), and the maximum power transfer plots (with and without PCBM) are shown in Figure S10 (f and g), with descriptions provided in the SI. Shuai *et al.*[66] reported similar analysis in $Ba_{0.85}Ca_{0.15}Sn_xZr_{0.1-x}Ti_{0.9}O_3$ piezoelectric nanogenerators by varying Sn and Zr concentrations to match the external load for enhanced power output[66]. The output voltage generated from the piezoelectric devices based on $(BuA)_2FAPb_2Br_7$ thin-films with a PCBM layer is applied to a bridge rectifier and a 1 µF storage capacitor, as shown in Figure S11a. The piezoelectric voltage stored in the capacitor rapidly increased from 0.13 V to 0.5 V within approximately 10 seconds and then saturated, as shown in Figure 3g. The corresponding piezoelectric voltage stored in the capacitor for the nominal $n = 2$, 4 and 5 phases are shown in Figure S11b. The thickness of the $(BuA)_2FAPb_2Br_7$ thin film piezoelectric devices were varied over the range of 1.3 µm to 2.7 µm and observed a voltage increment from 14.4 V to 21.4 V without much change in the piezoelectric current as shown in the Figure S11c along with the description in SI.

After studying the effect of the PCBM passivation layer and poling effect, the piezoelectric response is investigated when subjected to combined illumination and mechanical loading. Under ultraviolet (UV) and visible light illumination, the piezoelectric voltage from the $(BuA)_2FAPb_2Br_7$ thin films is reduced. However, a pronounced enhancement in the piezoelectric voltage is observed under IR light illumination; these results are shown in Figure 3h. Specifically, the piezoelectric voltage decreases by a factor of approximately 0.8 and 0.7 times under visible light and UV light, respectively. Since piezoelectric voltage is a surface phenomenon, the photo-generated charge carriers can affect the voltage neutralisation (screening), which can account for the decrease in the voltage when subject to UV and visible light illumination. The higher photon energy of the UV and visible light is capable of band-to-band excitation and hence the formation of more photogenerated charge carriers. This effect is more apparent in UV light due to more photo-induced carriers than visible light (due to band edge absorption), which lowers the piezoelectric voltage. However, in contrast, the piezoelectric current increases when subjected to UV and visible light sources, as shown in Figure 3i. Generally, the piezo-generated current signal is weaker than the voltage signal, however the light-induced additional electron-hole pair generation makes the piezoelectric material more electrically conductive, resulting in a rise in the current. The trap filling by the photogenerated carriers can also enhance carrier mobility. There are less visible light-generated photo-carriers in the $(BuA)_2FAPb_2Br_7$ thin-film material compared to when illumination by UV light, as most of the visible spectrum is outside the material's bandgap (Figure 1c). As a result, the piezoelectric current enhancement under visible light is 1.3 times compared to dark condition, whereas under UV light, it rises to 1.4 times. Previously, Kumar et al tested $Cs_3Sb_2I_9$/ PVDF under visible light and observed that the resulting piezoelectric voltage decreased to 29% as compared to dark condition[67]. Similarly, a piezoelectric voltage decrease under visible light has been reported in PVDF-$C_3H_7NH_3PbI_3$[68], PVDF-$FAPbBr_3$[69], and in $MAPbI_3$[70]. In contrast, the piezoelectric voltage and currents are increasing when subject to IR light by around 1.5 times, as compared to the dark condition. However, the photo-energy associated with IR light is below the band gap of the R-P $n = 2$ phase of $(BuA)_2FAPb_2Br_7$, therefore no band-to-band absorption is expected. Instead, the presence of IR light can generate additional charges due to the pyroelectric (IR light on/off cycles) effect as a result of changes in polarization due to temperature fluctuations, and excite infrared-active vibrational modes of the organic BA and FA cations and lattice vibrations, which in turn can complement the piezoelectric signal. Previous reports have shown that, under IR light excitation, the rotational dynamics of organic spacer cations can align their dipole moment, and the resulting lattice coupling can induce distortions and changes in the surrounding halide octahedra[71–73]. At present, the relative contribution of each mechanism remains unclear and requires further experimental investigation.

A similar IR light-induced enhanced voltage response is observed in the $(BuA)_2FAPb_2Br_7$ thin film piezoelectric devices under the vibrational energy harvester mode, using a cantilever-type structure as shown in the figure S12a and more details are provided in the SI. A constant-amplitude vibrational voltage of approximately 5 mV was generated at a frequency of 11 Hz, applied to a test mass of approximately 3 g, and it was enhanced to around 55 mV under an IR light (Figure 3j). The vibrational voltage decreases to approximately 30% and 40% of its dark-condition value when the $(BuA)_2FAPb_2Br_7$ thin film is exposed to visible and UV light, respectively, as shown in Figure S12b, which is consistent with similar light-induced effects typically observed in piezoelectric-energy-harvesting devices. A similar IR light-induced 10-fold enhancement in vibrational energy harvesting is shown for nominal phases ($n$ = 2, 4 and 5), as given in Figure S12 (c to e). As outlined above, the enhanced piezoelectric output under IR illumination may originate from a combination of infrared-active molecular vibrations of the organic cations, lattice phonon excitation, and pyroelectric effects that arise from photothermal heating. Further studies are required to distinguish the relative contributions of these mechanisms.

**Figure 4**a illustrates the normal biological movements of the human body, where figures 4b and 4c illustrate the $(BuA)_2FAPb_2Br_7$ thin-film piezoelectric output voltages based on range of human body movements such as finger bending, wrist bending, single/double finger tapping, and punching. The piezoelectric peak-to-peak output voltage of the corresponding actions is 2, 5, 7, and 9 V, rising to 13 V for punching, as shown in Figure 4b. The piezoelectric voltage outputs increase linearly from elbow bending, knee bending, toes, and ankle movement, with these actions lead to the peak-to-peak piezoelectric voltage changing from 4, 6, 15, and 18 V, respectively, see Figure 4c. Ankle movements produced the highest voltage among all human body motions, since this action produces a large stress on the piezoelectric devices. The variations in piezoelectric output voltages across different body movements suggest that this device could be developed into a multifunctional sensor capable of differentiating between various types of mechanical stimuli. Maximum power transfer under finger tapping and toes pressing is calculated by varying the resistance values from 1 Ω to 1 GΩ, where the maximum power was found to be approximately 3.4 µW for finger tapping and 9.2 µW for toe pressing at 10 MΩ for both activities, as shown in Figure 4d. Previously, Han et al. reported that carbon nanotube/halide nanocrystal/(PVDF-TrFE) composite nanofibers for pressure sensors, as they have high sensitivity to different types of human body movement[74]. The $(BuA)_2FAPb_2Br_7$ thin film piezoelectric devices, both with and without the PCBM layer, were tested for 10,000 cycles

at a constant 20 N cyclic force, where no decrease in the piezoelectric voltage throughout the cycle (Figure 4e), demonstrating the excellent performance stability of the fabricated piezoelectric devices. Furthermore, the voltage stability of the n = 2 R-P HHP device [Figure S12(f)] was evaluated over a period of 90 days, starting from the as-prepared state. No significant deviation in the measured output voltage was observed throughout this period. These results further support the reliability and long-term stability of the device’s piezoelectric response.

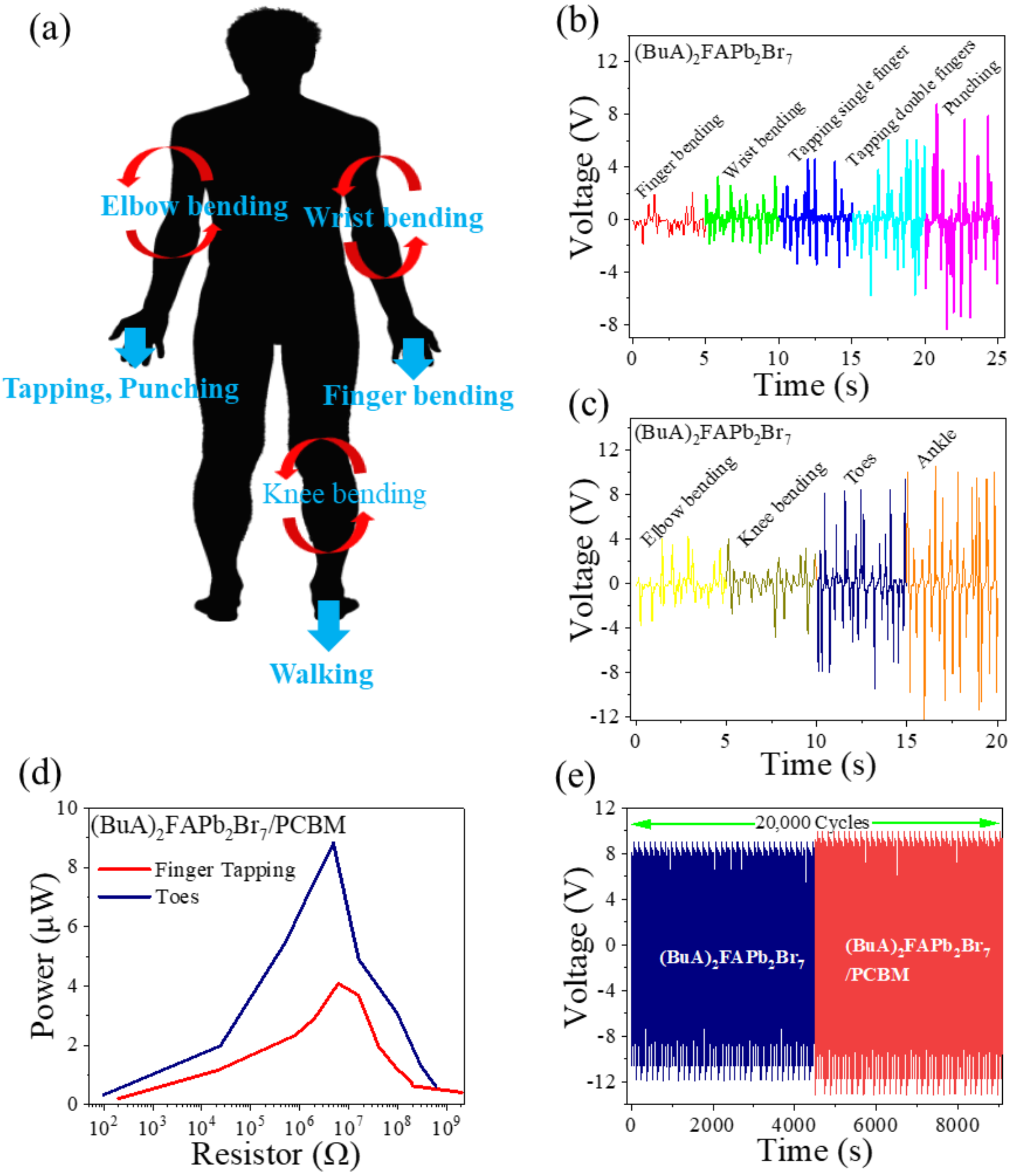

**Figure 4**: (a) Human body biological movements, (b) and (c) Graph representing the $(BuA)_2FAPb_2Br_7$ thin film based piezoelectric device voltage output from human actions over time, (d) Graph representing the output power from $(BuA)_2FAPb_2Br_7$ thin film piezoelectric devices over different ranges of load resistors corresponding to different human movements, (e) Piezoelectric voltage output of $(BuA)_2FAPb_2Br_7$ thin film devices with/without PCBM thin film over a period of 20000 cycles when subject to a constant force of 20 N.

# 3. Conclusion

We investigated the ferroelectric, pyroelectric and piezoelectric responses and mechanical energy harvesting performance of layered Ruddlesden–Popper $(BuA)_2FAPb_2Br_7$ halide perovskite thin films with $n$ = 2-5. The $n = 2$ film, $(BuA)_2FAPb_2Br_7$, exhibited a high saturation polarisation of ~ 28 $\mu C\ cm^{-2}$ and a polarisation of 9.4 $\mu C\ cm^{-2}$ as determined by positive-up-negative-down (PUND) measurements. Berry-phase density functional theory (DFT) calculations gave a spontaneous polarization magnitude of 16.7 $\mu C\ cm^{-2}$ for the polar $Cmc2_1$, structure relative to the nonpolar Cmcm reference. The $n = 2$ film also exhibited an effective piezoelectric coefficient of approximately 70.7 $pm\ V^{-1}$ and an estimated pyroelectric coefficient of 0.1 $nC\ cm^{-2}K^{-1}$.

. The ferroelectric and piezoelectric properties of the $(BuA)_2FAPb_2Br_7$ thin films were further enhanced with the introduction of a PCBM barrier layer, electrical poling and application of illumination. A strong enhancement in vibrational energy harvesting is observed under IR light illumination, implying the strong potential for multi-source energy harvesting, such as a combination of light, strain and heat.

Flexible piezoelectric devices based on the $n = 2$ film also generated electrical output in response to human motion. Overall, these results highlight the potential of layered two-dimensional Ruddlesden–Popper $(BuA)_2FAPb_2Br_7$ thin films possess multi-functional properties for flexible energy harvesters operating under integrated, lightweight, compact multisource excitation and IR illumination.

# 4. Experimental Section

## 4.1 Precursor Solution Preparation

The 1 mol of $(BuA)_2FA_{n-1}Pb_nBr_{3n+1}$ ($n$ = 2 and 3) precursor solution was prepared by mixing BuABr (308.1 and 308.1 mg), FABr (124.98 and 249.96 mg) & $PbBr_2$ (734.02 and 1101.3 mg) in N, N-Dimethylformamide (DMF) and Dimethyl sulfoxide (DMSO) with 970:30 mL respectively. In addition, 0.5 mol of $(BuA)_2FA_{n-1}Pb_nBr_{3n+1}$ ($n$ = 4 and 5) precursor solution was

prepared by mixing BABr (154.05 and 308.1 mg), FABr (124.98 and 249.96 mg) & $PbBr_2$ (734.02 and 1101.3 mg) in N, N-Dimethylformamide (DMF) and Dimethyl sulfoxide (DMSO) with 970:30 mL respectively. The $(BuA)_2FA_{n-1}Pb_nBr_{3n+1}$ ($n$ =2- 5) precursor solution was stirred at room temperature for 1 hour. The $PC_{61}BM$ (PCBM) solution was prepared by mixing 13 mg of PCBM in 1mL of chlorobenzene (CB) and this solution was stirred at 60 $^oC$ for 4-5 h, and finally, this solution was filtered with a 0.2 μm filter before depositing. The polydimethylsiloxane (PDMS) base and curing agent (in a 90:10 volume ratio) were homogenized using vacuum mixing until all air bubbles in the solution disappeared. This vacuum mixing helps eliminate air bubbles, thereby promoting consistent crosslinking of PDMS with the curing agent. FABr (>99.99 % purity), and BABr (>99.99 % purity) were purchased from Greatcell Solar, and $PbBr_2$ (≥ 98.0% purity) were purchased from TCI chemicals. The $PC_{61}BM$ (>99.5 % purity) were purchased from American Dye Source Inc. Dimethyl sulfoxide (DMSO, anhydrous, ≥ 99.9%), N,N-dimethylformamide (DMF, anhydrous, 99.8%), chlorobenzene (anhydrous, 99.8%) were purchased from Sigma Aldrich. SYLGARD -184 silicone elastomer base and curing agent were purchased from Sigma Aldrich. The $(BuA)_2FA_{n-1}Pb_nBr_{3n+1}$ ($n$ = 2-5) and PCBM precursor solution was prepared inside a glove box filled with $N_2$ ($H_2O$ and $O_2$ level 0.5ppm).

To improve the uniformity and phase formation of $BA_2FA_{n-1}Pb_nBr_{3n+1}$ (n = 2–5) thin films under ambient processing conditions, the blade-coating conditions were systematically optimised. The optimization involved varying the precursor concentration (0.5 and 1 M), blade-coating speed (5–25 mm/s), solution volume (5-20 μL), and annealing temperature, while avoiding temperatures that could induce unwanted phase transitions. We also investigated device areas of 1, 2, and 5 $mm^2$ and found that 1 $mm^2$ devices provided the best ferroelectric device performance. Despite these optimizations, the nominal precursor stoichiometry did not always correspond to the targeted RP phase. In particular, the nominal n = 3 composition consistently formed a predominantly n = 2 RP phase, whereas higher nominal compositions (n = 4 and 5) have formed a mixed 2D-3D-like perovskite phase. These observations suggest that controlling crystallization and stabilizing higher-order RP phases remain challenging in FA-based bromide perovskites. Further optimization of crystallization kinetics and growth conditions will therefore be necessary to achieve phase-pure, high-quality higher-n RP thin films.

## 4.2 Ferroelectric Device Preparation

The ferroelectric device fabrication started with the sequential cleaning of the glass substrates using sonication in sodium dodecyl sulphate (SDS), deionized water, acetone, and isopropyl alcohol for 20, 15, 15, and 15 minutes, respectively. The substrates were then cleaned with UV-ozone for 15 minutes in a UV-Ozone cleaner. Following that, we deposited a 100 nm thick aluminium (Al) bottom electrode on a cleaned glass substrate using a thermal evaporator under a vacuum of $10^{-6}$ mbar. Then, the prepared $(BuA)_2FA_{n-1}Pb_nBr_{3n+1}$ ($n$ = 2- 5) perovskite precursor solution (10 µL) was dropped on an Al/Glass substrate to produce thin films using a blade coater at a blade (AR TFC-200) speed of 15 mm $s^{-1}$, then followed by vacuum annealing at room temperature (RT) for 20 minutes. On top of the deposited $(BuA)_2FA_{n-1}Pb_nBr_{3n+1}$ ($n$ = 2 to 5) HHPs thin film as shown in Figure S1, we added further a thinner PCBM (40 nm) layer which was deposited using a spin coater for 2000 rpm with 1000 ramp rate for 60 s and vacuum annealed at RT for 2h under $N_2$ glove box. Finally, 100 nm thick Al top electrodes were deposited on top of thin film using a thermal evaporator. Blade coating of the active layer was done inside a wet deck under the normal ambient conditions. PCBM deposition was undertaken inside a $N_2$ filled glovebox.

## 4.3 Piezoelectric Energy Harvesting Device Fabrication

A blade coating technique was employed to fabricate flexible $(BuA)_2FA_{n-1}Pb_nBr_{3n+1}$ thin films on the cleaned ITO/PET substrate. Indium Tin Oxide (ITO) coated polyethylene terephthalate (PET) substrates were purchased from Sigma Aldrich. Here a 10 µL of the parent solution (preparation details above) was dropped gently onto the ITO/PET substrate, with a controlled blade speed of 15 mm $s^{-1}$ for uniform film formation. Finally, the film was subject to vacuum annealing at RT for 20 minutes. On the other side, a PDMS: curing agent (10:1) precursor was dropped on the ITO/PET substrate for spinning at 3000 rpm with a 2000 ramp rate for 40 seconds and dried for 5 minutes at 100 °C. Then, finally, we sandwich the PDMS-coated film and perovskite film and cure to assemble a structure at RT for 5 hours, making sure that the final device structure is a well-adhered composite.

## 4.4 Characterisation of the Halide Hybrid Perovskite (HHPs) Thin Films

The UV–Vis absorption spectra of $(BuA)_2FA_{n-1}Pb_nBr_{3n+1}$ ($n$ = 2 to 5) HHPs thin films on glass substrate were recorded using a Cary 300 Bio Spectrometer over the wavelength range 300 – 800 nm. The thickness of the $(BuA)_2FA_{n-1}Pb_nBr_{3n+1}$ perovskite films was measured using a Dektak 150 Stylus profilometer. A Bruker D8 Discover (EIGER2R-500K 2d detector) instrument was used to measure the X-ray diffraction pattern of the prepared perovskite thin films. Data were recorded in $2\theta$, the range from 2° - 60°, with a step size of 0.02° and time step of 1 second, and cumulative time per step (2d detector) of 777 s. Powder X-ray diffraction data were collected on a Panalytical Empyrean diffractometer operating in Bragg-Brentano geometry. $CuK_{a1}$ radiation and an X’Celerator detector were used. Data were collected at room temperature over the range 2° - 70°, with a step size of 0.0001° and a time per step of 5 ms. A HITACHI S-4800 scanning electron microscope (SEM) was used for measuring the surface morphology of the prepared perovskite thin films. The thermodynamic properties and Curie temperature of the perovskite thin film were recorded using the NETZSCH DSC 204F1 differential scanning calorimetry instrument, with a 10 K $min^{-1}$ heating and cooling cycles using aluminium crucibles under a nitrogen atmosphere. Raman spectrum of HHPs thin films studied by using the Perkin Elmer System 2000 (FT) Raman instrument with a 785 nm laser light source. The Carl Zeiss optical microscopy (serial no: 3140000772) was used to study the morphological features of HHPs' thin films at the micrometer scale. The leakage current of the perovskite thin film was recorded using the Ossila Source Measure Unit (SMU) with voltage sweeping from -5 to +5 V at 0.02 $Vs^{-1}$ scan rate. The temperature-dependent dielectric measurement was carried out using the Zurich instrument impedance analyzer, which is coupled with the Linkam temperature controller stage.

## 4.5 Characterisation of the Ferroelectric & Piezoelectric Properties of HHPs Thin Films

Topographical surface images with the electromechanical coupling ($d_{33}^{eff}$) of perovskite thin films at the nanoscale were recorded by using piezoelectric force microscopy (PFM), which was from the Bruker company, using a multi-mode 8 model. The scanned area of the thin film is 50 µm x 30 µm, and the spring constant of the PFM cantilever tip is 2.7 N $m^{-1}$, followed by 2.7 µm and 80 kHz are the diameter and resonance frequency of the tip, respectively. The piezoelectric coefficient ($d_{33}$) of $(BuA)_2FA_{n-1}Pb_nBr_{3n+1}$ ($n$ = 2 to 5) HHPs thin films was recorded using a piezo test $d_{33}$ piezometer (PM300) a constant static force of 10 N. Ferroelectric Polarization - Electric Field (*P-E*) hysteresis loops of perovskite thin film was measured using the Radiant Precision Premier II ferroelectric tester. Here, sweeping voltages and applied frequency are based on the material saturation polarization and coercive fields. The PUND measurement of $n$= 2 to 5 HHPs ferroelectric devices was also carried out using the same ferroelectric tester; here, the pulse widths & pulse delays are approximately in the ranges of 0.09 to 0.12 ms and 90 to 105 ms, at a pulse voltage of 90 V. The pyroelectric current of a ferroelectric device was measured using an electrometer (Keithley, 6517B) under an infrared light on/off cycle. The linear motor (HF01-37, 0150-5005) is used to apply a precise variable force on the HHPs' piezoelectric devices, enabling the force-dependent measurement of piezoelectric voltage and current signals from these devices. This setup consists of a linear motor piston integration with a controller unit connected to a data processing unit, which is controlled by software. The HHPs piezoelectric devices are mounted on a fixed sample stage at a distance of 85 mm from the home position of the linear motor piston. The variable force applied on the piezoelectric devices is calculated from the variable motor speed at a constant applied mass. Both ends of the piezoelectric devices copper wire are connected using the silver paste. These two terminals, connected by an oscilloscope (Tektronix TBS 0152 B), were used to measure the piezoelectric voltage and current signals.

A trans-impedance amplifier (M00623367) is used for converting the piezoelectric voltage signals into current signals. We studied the vibration voltage properties of $(BuA)_2FA_{n-1}Pb_nBr_{3n+1}$ ($n$ = 2 to 5) HHPs thin films and modified their piezoelectric device structure to a cantilever mode. We attached these thin films on the top of a 150 μm-thick flexible stainless steel cantilever beam using double-sided tape, as shown in Figure S12a. This cantilever structure was then mounted on a standard electrodynamic vibrational shaker unit (Labworks Inc., ET126), which is driven by a function generator (TTi TG1000) and a power amplifier (Modal Shop Inc., 2050E05) to produce sinusoidal oscillations at a variable resonance frequency. We tested the vibration voltages of these $(BuA)_2FA_{n-1}Pb_nBr_{3n+1}$ ($n$ = 2 to 5) thin films across a frequency range of 10 to 1 kHz and selected 11 Hz as the resonance frequency since this is where we found the maximum vibrational voltage, which aligns with our previous measurements of ferroelectric and piezoelectric properties. A test mass of approximately 3 grams was attached to the free end of the cantilever, and the displacement amplitude was found to be about 12.2 to 12.6 mm. The vibrational voltage was measured using a high-precision digital storage oscilloscope (Agilent MSO7012B.) with high input impedance, and a high-precision accelerometer (PCB Piezotronics 355B04 5247 and 482A21 amplifier) was used to record its displacement.

## 4.6 Density Functional Theory (DFT) Calculations

Periodic density functional theory (DFT) calculations were performed using the VASP code[75]. The dispersion corrected meta-GGA functional SCAN+rVV10 was used throughout[76]. Core electrons were modelled using the projector augmented-wave method with the conventional choice of valence electrons except that Pb 5*d* electrons were included as valence electrons[77,78]. The published structure of $(BuA)_2FAPb_2Br_7$ in the polar spacegroup $Cmc2_1$ was used as a starting point for geometry optimisation and positions and unit cell parameters optimised until forces fell below $10^{-3}$ eV/Å[79]. Values for the macroscopic polarisation were calculated using the Berry phase approach following the Modern Theory of Polarization[80]. Due to the relatively small value of $-5.05$ μC $cm^{-2}$ for the quantum of polarization in the relevant *c* direction, polarization branches were calculated along a series of small displacements from a non-polar reference structure. A symmetrised structure in space group *Cmcm* was constructed to act as the reference structure, and the Bilbao crystallographic server used to generate structures along a path from the reference structure to the DFT optimised $Cmc2_1$ structure. The correct value of the polarization was then obtained by following the continuous branch from the known 0 μC $cm^{-2}$ value of the *Cmcm* structure.

### Acknowledgements

LKJ acknowledges funding from UKRI-FLF through MR/Y011686/1. CB acknowledges support of UKRI Frontier Research Guarantee on “Processing of Smart Porous Electro-Ceramic Transducers - ProSPECT”, project No. EP/X023265/1. QW acknowledges support from the UKRI Postdoctoral Fellowship Guarantee (Project No. EP/Y017412/1). LKJ and JLP acknowledge Emma Pasqualini for her attempts to synthesize the single crystals.

### Competing Interest declaration

The authors have no competing interest to declare.

### Author contribution declaration

LKJ conceptualised the project, secured the funding, collected part of the experimental data, supervised the research, and contributed to manuscript preparation. RSM led the majority of the experimental work, including the fabrication and characterisation of the ferroelectric, pyroelectric, and piezoelectric thin films and devices. QW and CRB contributed to the pyroelectric and piezoelectric coefficient measurements and critically reviewed the manuscript. MD performed the DFT calculations and contributed to manuscript writing. JLP carried out the XRD structural analysis, performed the associated calculations, and contributed to manuscript preparation. TG and SB contributed to the fabrication and testing of the vibrational energy harvester devices. All authors reviewed the manuscript, provided critical feedback, and approved the final version.

## Data availability statement

*The research data supporting this publication can be accessed at* https://doi.org/10.17630/1a88b40f-ae9b-436d-82df-0b45a14c3dfe